\documentclass[aps,prl,twocolumn,superscriptaddress,floatfix,longbibliography]{revtex4-2}
\usepackage{amsmath,amssymb,bm,graphicx}
\usepackage{hyperref}
\newcommand{\dd}{\mathrm{d}}
\newcommand{\eps}{\bar\epsilon}
\newcommand{\Ku}{\mathrm{Ku}}
\newcommand{\pair}[1]{\left\langle #1\right\rangle_{\rm p}}
\newcommand{\eul}[1]{\left\langle #1\right\rangle_{\rm E}}
\graphicspath{{figs/}}
\begin{document}

\title{The Cascade Remembers: Measuring the Coherence of Turbulence}

\author{Raul Jimenez}
\affiliation{ICCUB, University of Barcelona,
Mart\'i i Franqu\`es 1, 08028 Barcelona, Spain}
\affiliation{ICREA, Pg.~Llu\'is Companys 23, 08010 Barcelona, Spain}

\author{David N. Spergel}
\affiliation{Flatiron Institute, 162 Fifth Avenue, New York, NY 10010, USA}

\begin{abstract}
Since Richardson, pair dispersion studies have assumed tracers sample the flow uniformly. We show they do
not. Our statistic $B(t)$ compares the coarse-grained dissipation at pair midpoints to its Eulerian average.
Uniform sampling gives $B(t)=1$; in kinematic simulations it grows with the cascade correlation time. For
$2000$ pairs tracked in the Johns Hopkins $1024^3$ run, $B(t)-1=0.046\pm0.010$ at $35\eta$, with a placebo at
unity. In the frozen $32768^3$ field at $Re_\lambda=2556$, $B(t)-1=0.08$--$0.12$ to $300\eta$ (up to $5\sigma$).
Read through a closure, pairs keep their cascade state for under a fifth of their separation time.
\end{abstract}

\maketitle

All analyses of pair dynamics assume that pairs sample the flow uniformly. This Letter shows that they do not.

Every dimensional derivation of Richardson's law~\cite{Richardson1926}, starting with
Obukhov's~\cite{Obukhov1941}, makes one substitution that is not a
similarity hypothesis. The separation obeys $\dd\bm r/\dd t=\delta\bm u^{(L)}(\bm r)$, with $\delta\bm u^{(L)}$
the velocity difference along the pair trajectory, and the argument replaces its statistics by those of the
Eulerian increment at the same separation, $\delta u^{(L)}(r)\simeq|\delta\bm u^{(E)}(r)|$, on the intuition that
eddies of size $r$ set the separation rate. The exact moment hierarchy
$\dd\pair{r^p}/\dd t=p\pair{r^{p-1}\delta u^{(L)}_\parallel}$~\cite{Novikov1989,Boffetta1999} closes only with
this assumption, and the multifractal predictions for the dispersion exponents $\alpha_p$ come from evaluating
that correlation with Eulerian statistics~\cite{Boffetta1999,Biferale2014}. The turbulence community has been misled by excessive confidence in the Kraichnan model~\cite{Kraichnan1968},
whose velocity is white in time, so that pairs do sample it as random points would. In the language of refined
similarity~\cite{Obukhov1962,Kolmogorov1962}, a pair is assumed to see a coarse-grained dissipation rate $\epsilon_r$ distributed as at a random
point at the same scale. This has been tested only through exponents. Lagrangian structure functions at fixed
separation give back the Eulerian $\zeta_p$~\cite{Boffetta1999,Lvov1997}, but equal exponents do not mean that
pairs see the cascade at the Eulerian rate, which is a question about amplitudes at fixed $r$. Chen \emph{et al.}~\cite{Chen1993} have already shown that the Eulerian
counterpart of this assumption fails, since velocity increments are correlated with the locally averaged
dissipation.

\begin{figure}[t]
\centering\includegraphics[width=\columnwidth]{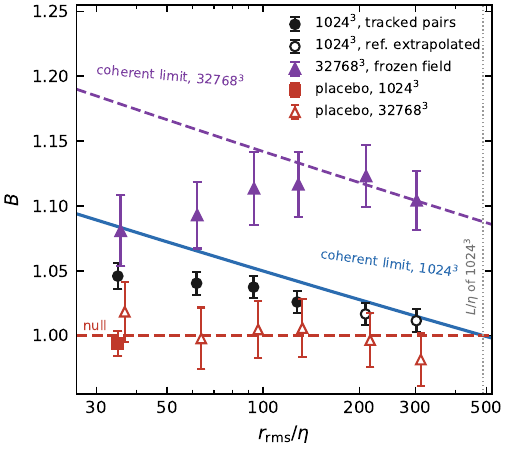}
\caption{\textbf{$B(t)$ [Eq.~\eqref{eq:B}] in the Johns Hopkins database.} Circles show $2000$ pairs tracked through the $1024^3$
simulation (open where the fitted Eulerian reference is extrapolated beyond its range), and triangles $2000$
pairs evolved through the frozen $32768^3$ field at $Re_\lambda=2556$ (we evolve their separations through the frozen field with each midpoint held fixed). The placebo arms are in red. The solid
and dashed curves give the coherent-cascade limit $e^{-\lambda\chi(1/3)}$, with $\lambda=\ln(L/r)$ and the log-Poisson
value $\chi(1/3)=-0.031$ [Eq.~\eqref{eq:chidef}], at the two cascade depths, and the
red dashed line is the fast-cascade null. The data fall between the two limits, and the tracked pairs approach
the null as $r\to L$.}
\label{fig:jhtdb}
\end{figure}

In this Letter we test the assumption directly. We define a statistic, $B(t)$, that compares the dissipation
coarse-grained at the scale of each pair, measured at its midpoint, with its Eulerian average at the same
scale. If pairs were randomly distributed over the flow, then $B(t)=1$. In synthetic turbulence, where the cascade
correlation time is a free parameter, $B(t)$ grows monotonically with it. As Fig.~\ref{fig:jhtdb} shows, and as we discuss below, in Navier--Stokes turbulence $B(t)$ is
not unity. Pairs tracked through the Johns Hopkins turbulence database~\cite{Li2008,JHTDB1024} at $Re_\lambda=433$ depart from $B(t)=1$ at $4.5\sigma$
while a placebo stays at unity, and at $Re_\lambda=2556$, in the frozen field, the excess is larger and persists
to $300\eta$.

\paragraph*{A new two-point statistic $B(t)$.}

Since Richardson's work~\cite{Richardson1926}, physicists have followed pairs of particles in turbulent flows to
learn about the cascade. A single tracer is swept by the energy-containing eddies, while a pair at separation
$r$ is, to leading order, insensitive to sweeping and is pulled apart by eddies of its own
size~\cite{Batchelor1952,Monin1975}. The inertial range thus enters pair statistics directly, and they have been
measured by particle tracking in three-dimensional laboratory flows~\cite{OttMann2000,Bourgoin2006,Ouellette2006}
and in quasi-two-dimensional ones~\cite{Jullien1999}, and in direct numerical simulations at increasing Reynolds
number~\cite{YeungBorgas2004,Biferale2005,Buaria2015}. Averages at fixed time turned out to be a poor choice,
because crossovers at the initial and integral scales flatten $\pair{r^2}(t)$ from both ends, and averages at
fixed scale (finite-size Lyapunov exponents, doubling and exit times) were introduced to remove
them~\cite{Aurell1996,Artale1997,Boffetta1999,BoffettaSokolov2002}. The statistic we propose belongs to that
tradition and does not require a scaling range.

Pairs also raise a more fundamental question. Richardson's law does not depend on the initial separation $r_0$,
so pairs released from the same point still separate, at a rate set by the cascade alone. The Lagrangian flow
of a rough velocity field is not deterministic. This spontaneous stochasticity is established exactly in the
Kraichnan ensemble~\cite{Kraichnan1968,GawedzkiHorvai2004,Falkovich2001} and underlies the generalized-flow and Onsager-type
analyses~\cite{EVandenEijnden2000,DrivasEyink2017,EyinkDrivas2015}. For a given exponent it is quantified by an
amplitude, and memory along the path of a pair can change amplitudes by orders of
magnitude~\cite{EyinkBenveniste2013}. How long a pair remembers therefore decides whether amplitudes can be
compared at all.

What links a pair to the cascade is the dissipation rate coarse-grained over the pair,
\begin{equation}
\epsilon_r(\bm x)=\frac{1}{V_r}\int_{|\bm y-\bm x|<r/2}\! 2\nu S\!:\!S \,\dd^3y ,
\label{eq:omega}
\end{equation}
where $S$ is the strain-rate tensor, $\bm x$ the midpoint of the pair, $r$ its separation and $V_r$ the volume
of the ball. To motivate the form of the statistic, we model the joint distribution of separation and local
intensity, $P(r,A_r,t)$, in the diffusive limit as
\begin{equation}
\partial_tP=\frac{1}{r^{d-1}}\partial_r\!\left[ r^{d-1}K\,\partial_rP\right]+\mathcal L P ,
\label{eq:joint}
\end{equation}
with
\begin{equation}
K = C_K \eps^{1/3} r^{4/3} A_r, \qquad
A_r \equiv \left(\frac{\epsilon_r}{\eps}\right)^{1/3},
\end{equation}
$\int\mathcal L P\,\dd\ln A=0$ and $\omega_r\equiv\ln(\epsilon_r/\eps)=3\ln A_r$. We leave the cascade operator
$\mathcal L$ unspecified, since its correlation time $\tau_\omega$ is what we are after. Two integrations by
parts, which use only probability conservation and $r\partial_r(r^{4/3}A_r)=\tfrac43\,r^{4/3}A_r$ at fixed $A_r$,
give an identity that holds for any $\mathcal L$,
\begin{equation}
\frac{\dd}{\dd t}\pair{r^2}=2(d+\xi)\,C_K\eps^{1/3}\pair{r^{4/3}A_r},
\qquad \xi=\tfrac43 ,
\label{eq:identity}
\end{equation}
with prefactor $26/3$ in $d=3$, which we verify pointwise in every closure simulation below.

The properties of $A_r$ encode the statistics of the flow. Where the dissipation coarse-grained at scale $r$
equals its mean, $A_r=1$, and where it is larger, $A_r>1$. The cascade builds $A_r$ multiplicatively over the
depth $\lambda=\ln(L/r)$ between the integral scale and the
separation~\cite{Obukhov1962,Kolmogorov1962,MeneveauSreenivasan1991,Frisch1995}, and its Eulerian law is
\begin{equation}
\eul{A_r^{3q}}=\frac{\eul{\epsilon_r^{\,q}}}{\eps^{\,q}}
=\left(\frac{L}{r}\right)^{\chi(q)}=e^{\lambda\chi(q)} ,
\label{eq:chidef}
\end{equation}
where $\chi\equiv0$ would be Kolmogorov 1941~\cite{Kolmogorov1941} and a nonlinear $\chi$ is the signature of
intermittency~\cite{SreenivasanAntonia1997}. We define
\begin{equation}
B(t)=\frac{\pair{r(t)^{4/3}A_{r(t)}}}{\pair{r(t)^{4/3}\,\eul{A_{r(t)}}}} ,
\label{eq:B}
\end{equation}
where $t$ is the time since the pairs were released. Both averages run over the same pairs at time $t$, each
taken at its own separation $r(t)$, so $B(t)$ follows the pairs as they grow from $r_0$ towards $L$. Since $B(t)$
depends on time mainly through the scale the pairs have reached, we read it at fixed depth $\lambda$ in
synthetic turbulence and against $r_{\rm rms}(t)/\eta$ in the database.

Two limits bracket $B(t)$. If the cascade renews its state much faster than a pair separates, each pair draws
$A_r$ afresh from the Eulerian law at its current separation and $B(t)=1$. This is the fast-cascade null. In the
opposite, coherent limit a pair keeps its cascade state while it separates, so $r^{2/3}$ grows as $A_rt$ and
$\pair{r^2}\propto\eul{A_r^3}t^3=t^3$ exactly, because $\chi(1)=0$. Coherent pairs therefore spread at the rate
set by the mean dissipation, as in Richardson's law with its constant unrenormalized, whereas the Eulerian
assumption credits them only with $\eul{A_r}=e^{\lambda\chi(1/3)}$, which is below one by Jensen's inequality.
The ratio, $e^{-\lambda\chi(1/3)}$, is the coherent-cascade limit shown in Fig.~\ref{fig:jhtdb}. It grows with
the depth $\lambda$ of the cascade between $L$ and $r$, and so it is larger at $Re_\lambda=2556$ than at $433$.

\paragraph*{Synthetic turbulence.}
We first calibrate $B(t)$ in synthetic turbulence, where the cascade correlation time is set by hand. The
model is an incompressible velocity field in a three-dimensional wavelet expansion ($N=192$, eddy sizes
$\ell=4$--$64$ grid units) whose band amplitudes carry a lognormal modulation of strength $\sigma$. The wavelet
coefficients themselves decorrelate as Ornstein--Uhlenbeck processes with correlation time
$\tau_c(\ell)=\Ku\,(\ell/L)^{2/3}L$, so the Kubo number $\Ku$ sets the cascade correlation time in units of the
eddy turnover time. We track $8000$ pairs from $r_0=6$ grid units and compute $\epsilon_r$ by exact ball
convolution at each running separation, with three seeds per $(\Ku,\sigma)$, paired across $\Ku$.

\begin{figure}[h]
\centering\includegraphics[width=\columnwidth]{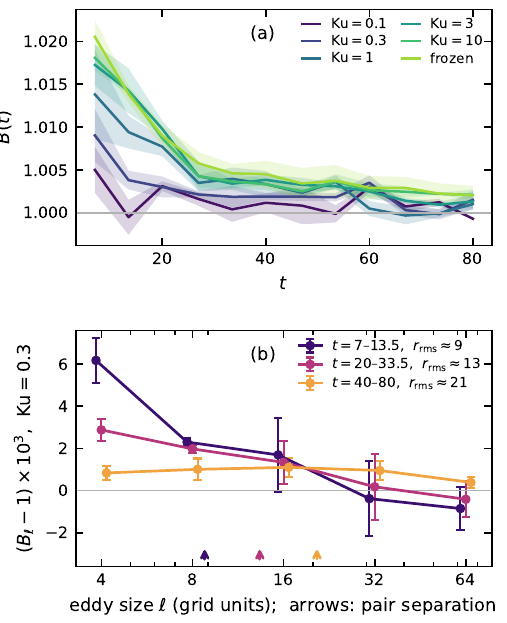}
\caption{\textbf{$B(t)$ in synthetic turbulence.} (a) Fixed Kubo number, $\sigma=1$, three seeds; the bands
show the seed-to-seed error. (b) $B_\ell$ at $\Ku=0.3$, computed from the dissipation of eddies of size $\ell$
alone, in three time windows (four seeds). Arrows mark the pair separation in each window. The excess is in the
eddies at and below the separation, and it fades as the pairs grow.}
\label{fig:kint}
\end{figure}

\begin{figure}[t]
\centering\includegraphics[width=\columnwidth]{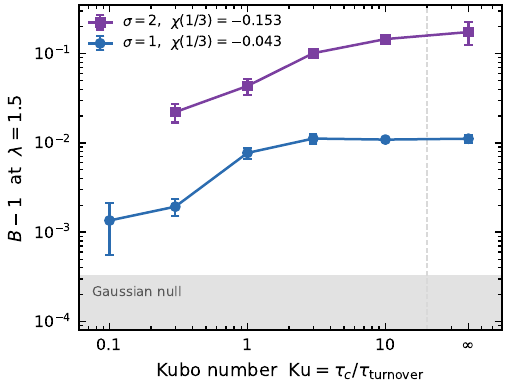}
\caption{\textbf{Calibration.} $B(t)-1$ at $\lambda=1.5$ as a function of the Kubo number for two modulation
strengths, three seeds each; $\infty$ is the frozen field. The lowest-$\Ku$ point of each arm is an upper
bound, read near the edge of its depth coverage. The band shows the same field without modulation.}
\label{fig:kin}
\end{figure}

Figure~\ref{fig:kint}(a) shows $B(t)$. The curves separate by $\Ku$ while the pairs are deep in the cascade and
merge again near the outer scale, where $B(t)$ must return to unity, so we read $B(t)$ at fixed depth $\lambda$
(Fig.~\ref{fig:kin}). At every depth $1.2\le\lambda\le2.0$, and in every seed, $B(t)$ grows monotonically with
$\Ku$. At $\lambda=1.5$ the excess rises by an order of magnitude, from $B(t)-1<0.002$ when the field renews within
a time step to $0.0112\pm0.0011$ when it is frozen, while the memory retained by the pairs (the correlation of
$\omega_r$ along their trajectories) goes from $0.03$ to $0.65$. Without the modulation, $|B(t)-1|<3\times10^{-4}$
at every $\Ku$. Over $0.9\le\lambda\le2.1$ the whole family follows a single law,
\begin{equation}
B(t)-1=A_\infty\,\frac{\Ku^{p}}{\Ku^{p}+\Ku_c^{p}}\,e^{k(\lambda-3/2)},
\label{eq:kubo}
\end{equation}
with $A_\infty=0.0108\pm0.0006$, $\Ku_c=0.74^{+0.16}_{-0.13}$, $p=1.5\pm0.3$ and $k=2.1\pm0.2$ at $\sigma=1$ (End
Matter). With $\Ku_c$ of order unity, $B(t)$ switches on when the correlation time becomes comparable to the
eddy turnover time. Both modulation strengths are more intermittent than real turbulence, $\chi(1/3)=-0.043$ and
$-0.153$ against the measured $-0.024$, so these fields calibrate how $B(t)$ depends on the correlation time and not
its amplitude.

Splitting the dissipation by eddy size shows which eddies carry the excess [Fig.~\ref{fig:kint}(b)]. At
$\Ku=0.3$, with the pairs at $r\simeq9$, it sits in the eddies at and below their separation,
$B_\ell-1=(6.2\pm1.1,\,2.3\pm0.2,\,1.7\pm1.8)\times10^{-3}$ for $\ell=4,8,16$, and eddies with $\ell\le8$ exceed
those with $\ell\ge32$ by $(4.9\pm0.9)\times10^{-3}$. In a frozen field the peak of this profile moves to larger
$\ell$ as the pairs grow (End Matter). A pair samples the eddies of its own size and smaller, then, and not the
larger ones that carry it around. Nor does the excess come from eddies that stay in place while the pairs cross
them. In the Castro synthetic model~\cite{Castro2026}, where each wavelet center is advected by the
velocity on larger scales, switching the advection on changes $B(t)$ by only $(0.2\pm0.4)\times10^{-3}$ (End Matter).

\paragraph*{Navier--Stokes turbulence.}
We now turn to the Johns Hopkins forced isotropic turbulence database~\cite{Li2008,JHTDB1024} ($1024^3$,
$Re_\lambda=433$; $\eta=2.80\times10^{-3}$ and $L=1.364$ are the database's long-time averages). We track $M=2000$ pairs from $r_0=0.05\approx18\eta$
with the database's Lagrangian integrator and compute $\epsilon_r$ as a Monte Carlo ball average of
$2\nu S\!:\!S$ over $N_f=8$ points within $r(t)/2$ of each midpoint. The estimator returns
$\langle\epsilon\rangle=0.0870$, against the published $0.0928$. The denominator uses the same estimator, so
that the finite-$N_f$ bias of $A$ cancels, and is a two-parameter power-law fit to
$\eul{e^{\omega_r/3}}=(r/L)^{-\chi(1/3)}$ over $43$ scales, propagated through the bootstrap. On the $8192^3$ and
$32768^3$ snapshots~\cite{Yeung2015,Yeung2018,Yeung2025}, two estimators with no systematics in common give $\chi(1/3)=-0.0243\pm0.0038$ (End
Matter).

\begin{table}[b]
\caption{$B(t)$ in the Johns Hopkins database for $M=2000$ pairs and $N_f=8$, tracked through the $1024^3$
simulation and evolved through the frozen $32768^3$ field with fixed midpoints, at the same $r_{\rm rms}$ to
within $2\%$. Errors include the uncertainty of the fitted reference; at $^\dagger$ the $1024^3$ reference is
extrapolated beyond its range. The placebo moves the sampling balls to random locations. It is shown at
$35\eta$, and at $32768^3$ it gives $0.98$--$1.02$ at all six separations.}
\label{tab:jhtdb}
\begin{ruledtabular}
\footnotesize
\begin{tabular}{lcccc}
 & \multicolumn{2}{c}{$1024^3$, tracked} & \multicolumn{2}{c}{$32768^3$, frozen}\\
$r_{\rm rms}/\eta$ & $B(t)$ & departure & $B(t)$ & departure\\
\hline
$35.0$ & $1.0458\pm0.0101$ & $4.5\sigma$ & $1.081\pm0.027$ & $2.9\sigma$\\
$61.8$ & $1.0403\pm0.0088$ & $4.6\sigma$ & $1.093\pm0.026$ & $3.6\sigma$\\
$93.2$ & $1.0373\pm0.0086$ & $4.4\sigma$ & $1.113\pm0.028$ & $4.0\sigma$\\
$127.7$ & $1.0258\pm0.0086$ & $3.0\sigma$ & $1.117\pm0.025$ & $4.6\sigma$\\
$209.0$ & $1.0166\pm0.0084^\dagger$ & $2.0\sigma$ & $1.123\pm0.024$ & $5.1\sigma$\\
$301.4$ & $1.0114\pm0.0087^\dagger$ & $1.3\sigma$ & $1.104\pm0.023$ & $4.6\sigma$\\
\hline
placebo & $0.9938\pm0.0096$ & $-0.7\sigma$ & $1.018\pm0.023$ & $0.8\sigma$\\
\end{tabular}
\end{ruledtabular}
\end{table}

Table~\ref{tab:jhtdb} and Fig.~\ref{fig:jhtdb} show the result. We find $B(t)>1$ throughout the inertial range, by
$4.6\%$ at $35\eta$, decaying towards the null once the pairs grow past $\sim L/4$, where the scales they sample
are no longer cascade scales. The signal is a correlation. Among pairs observed at a given instant, those that
have separated further sit where the coarse-grained dissipation is above the Eulerian law at their own
separation, while the unweighted pair average is not displaced.

We test our methods by comparing with a ``placebo''. We recompute the statistic with every separation $r(t)$
and every step of the estimator unchanged, but now position the sampling balls at random locations instead of
pair midpoints. It must return unity, and it returns $0.9938\pm0.0096$. An offset from the estimator would
appear in both arms, but a correlation between pairs and the cascade only in the first. Using the placebo as the
null, $B(t)-B_{\rm placebo}(t)=0.052\pm0.014$ at $35\eta$, a $3.7\sigma$ effect. The six separations share the same
$2000$ pairs, so together they make one $4.5\sigma$ measurement with a consistent shape (End Matter).

\paragraph*{The $32768^3$ field.}
The largest simulation in the database, at $Re_\lambda=2556$~\cite{Yeung2025}, is a single snapshot, so pairs cannot be tracked
through it. We can still evolve their separations through the frozen field with each midpoint held fixed (End
Matter). Each pair then keeps its environment, and $B(t)$ measures the correlation between pairs and the real
Navier--Stokes cascade at full coherence, with fifteen times the scale separation, $L/\eta\simeq7600$. For
$2000$ pairs released at $18\eta$, $B(t)=1.08$--$1.12$ at every separation from $36\eta$ to $300\eta$
($2.9$--$5.1\sigma$), while the placebo is consistent with unity (Table~\ref{tab:jhtdb}, Fig.~\ref{fig:jhtdb}). This exceeds
the tracked excess at every separation, as expected without renewal and with a deeper
cascade, and it has not relaxed by $300\eta$, which here is still deep in the cascade ($\lambda=3.2$). In a
frozen flow, the pairs that separate fastest sit in its most dissipative regions. An interesting future analysis would be to follow Lagrangian pairs in time in such large simulation.

\begin{figure}[t]
\centering\includegraphics[width=\columnwidth]{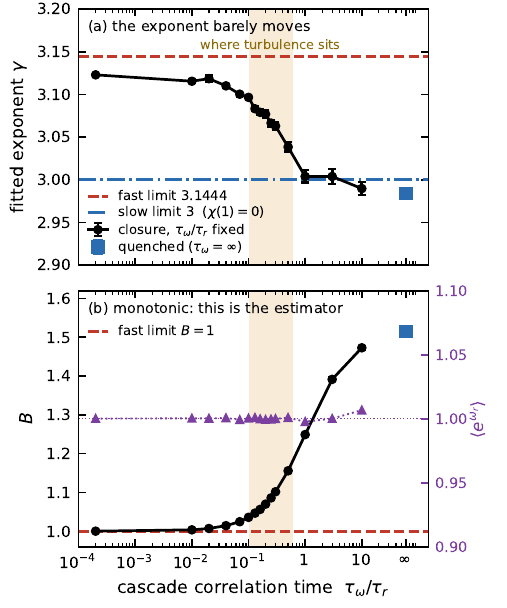}
\caption{\textbf{Calibrating the cascade memory.} (a) Fitted growth exponent along the renewal family of
Table~\ref{tab:scan}, with $\tau_\omega/\tau_r$ held fixed as the pairs separate. It falls monotonically from the
fast to the quenched value. The shaded band, $\tau_\omega/\tau_r\simeq C_K$, is where turbulence sits. (b) $B(t)$
for the same family, rising from $1$ to $1.52$, and $\eul{e^{\omega_r}}$ (purple), which the renewal
preserves.}
\label{fig:probe}
\end{figure}

\paragraph*{The memory time.}
Turbulence lies between the two limits of cascade memory. A pair separates on a time
$\tau_r=r^2/K\sim r^{2/3}/C_K\eps^{1/3}$, and an eddy of the same size turns over in
$r/\delta u_r\sim r^{2/3}/\eps^{1/3}$. Both scale in the same way, so $\tau_\omega/\tau_r\simeq C_K=O(1)$ at all
scales and there is no scale separation to exploit. To convert a measured $B(t)$ into $\tau_\omega/\tau_r$ we
calibrate it in the closure, Eq.~\eqref{eq:joint}. Each pair renews its cascade state at random times, redrawing
$\omega$ from the Eulerian law at its current separation, with $\tau_\omega/\tau_r$ fixed and
$\eul{e^{\omega_r}}=1$ preserved (End Matter). Along this family $B(t)$ increases monotonically, from $1.000$ when
the cascade renews instantly to $1.52$ when it is quenched [Fig.~\ref{fig:probe}(b), Table~\ref{tab:scan}].
Because $B(t)$ also grows with depth, we read it at the depth of the data, $\lambda=2.63$ for our point at
$35\eta$, where $B(t)$ goes from $1.000$ in the fast limit to $1.494$ in the quenched one. The quenched value lies above the
coherent limit, $e^{-\lambda\chi(1/3)}=1.08$ here, because quenched pairs also keep the spread of intensities
they had at release, at $r_0=10^{-5}L$ (End Matter). Inverting, we obtain
\begin{equation}
\frac{\tau_\omega}{\tau_r}\Big|_{r=35\eta}=0.16\;[0.12,0.19] ,
\label{eq:tauratio}
\end{equation}
which places the flow $9\%$ of the way from the fast limit to the quenched one. The scaling argument only says
that this ratio is of order unity, and Eq.~\eqref{eq:tauratio} gives its value. Within the closure, a pair
forgets the cascade state around it after about a sixth of the time it takes to separate.

\paragraph*{Fixed-scale diagnostics.}
Fixed-scale diagnostics have been seeing the same effect, less directly. The fastest-separating pairs deviate
from self-similarity and follow an inertial-range multifractal model~\cite{BoffettaSokolov2002,Biferale2005}.
The right tail of the separation PDF departs from Richardson's prediction~\cite{Scatamacchia2012,Biferale2014},
and the moments of inverse doubling times carry the Eulerian exponents $\zeta_p-p$~\cite{Boffetta1999}. All of
these show the Eulerian sampling assumption failing at $p\neq2$, where $\alpha_p$ is anomalous. $B(t)$ measures the
same failure at $p=2$, where the growth exponent cannot see it. The signs agree too, since pairs in
above-average $\epsilon_r$ separate faster, which shortens doubling times and fattens the right tail. What $B(t)$
adds is a single number, at fixed scale, that can be compared with $B(t)=1$.

\paragraph*{The growth exponent.}
One might hope to read the memory off the growth exponent of $\pair{r^2}$ instead, but this does not work. For
the log-Poisson cascade of She and L\'ev\^eque~\cite{SheLeveque1994,Dubrulle1994},
$\omega_r=\tfrac23\lambda+N_r\ln\tfrac23$ with $N_r\sim\mathrm{Poisson}(2\lambda)$, so that
$\chi(q)=\tfrac{2q}{3}+2[(\tfrac23)^q-1]$. A quenched cascade gives $\pair{r^2}\propto t^3$,
as shown above. A fast one averages the diffusivity at fixed $r$, $K_E\propto r^{\xi_E}$ with
$\xi_E=\tfrac43-\chi(\tfrac13)=1.36395$, and gives $t^{3.1444}$. The two limits differ in diffusivity by a Jensen
gap, between $\eul{A^3}=1$ and $\eul{A}^3$, a factor $2.88$ at the release scale of our runs, but in the exponent
by only $0.144$ (End Matter). Across the renewal family the fitted exponent falls monotonically from $3.12$ to
$2.98$ [Fig.~\ref{fig:probe}(a)], while $B(t)$ grows by a factor $1.5$. The reason is that, with
$\eul{A_r}=(L/r)^{\chi(1/3)}$, Eq.~\eqref{eq:identity} reads
$\dd\pair{r^2}/\dd t=2(d+\xi)C_K\eps^{1/3}L^{\chi(1/3)}B(t)\pair{r^{\xi_E}}$. For a self-similar pair PDF this
gives $\gamma=2(1+\dd\ln B/\dd\ln t)/(2-\xi_E)$, equal to $3.1444$ for $B(t)\equiv1$ and to exactly $3$ in the
quenched limit, where $\dd\ln B/\dd\ln t\to\tfrac32\chi(\tfrac13)$. Near both limits it reproduces the fitted
exponent within the finite-$r_0$ transient (Table~\ref{tab:scan}). The exponent sees only the logarithmic
derivative of $B(t)$, while the amplitude sees $B(t)$ itself. Measured exponents scatter around
$3$~\cite{Sawford2001,Bitane2012}, and at that precision they cannot locate $\tau_\omega$.

For a century, pair dispersion has been studied mostly through its growth exponent. That exponent is the wrong
tool for measuring how long pairs remember the cascade, since over the whole range of that memory time it
changes by only $0.14$. $B(t)$ is monotonic in this time, has an exact null and needs no scaling range,
and in Navier--Stokes turbulence, from $Re_\lambda=433$ to $2556$, it is not unity. Particle pairs do not sample
a turbulent flow uniformly, and the cascade state they see persists for a measurable fraction of their
separation time.

\begin{acknowledgments}
Supported by a grant from the Simons Foundation (00017375; RJ, DNS). AI usage: Claude Code was used to assist
with coding, computations, and graphic generation. The ideas, inferences, and results all originate in the
(human) brains of the authors. Claude and ChatGPT were used to check citations, spelling, grammar, and
inconsistencies. The original text was written by us, who are responsible for the results, findings, and
conclusions of this article. We thank the JHTDB team for making the data publicly available, and P. K. Yeung and collaborators for the $8192^3$ and $32768^3$ simulations.
\end{acknowledgments}

\onecolumngrid
\section*{End Matter}
\twocolumngrid

\paragraph*{The Kubo fit.}
We fit Eq.~\eqref{eq:kubo} by robust least squares to the $130$ seed-level points with $0.9\le\lambda\le2.1$ at
$\sigma=1$, dropping the first output as a release transient. The residual r.m.s.\ is $0.0019$, against a data
r.m.s.\ of $0.0041$, and the mean residual is within $\pm0.0005$ at every $\Ku$. For $\sigma=2$ we find
$A_\infty=0.14\pm0.02$, $\Ku_c=2.3^{+1.1}_{-0.7}$, $p=1.0\pm0.2$ and $k=1.3\pm0.2$. Resolved by eddy size, the
frozen field (two seeds) has the profile of Fig.~\ref{fig:kint}(b) with three to four times the amplitude, and
its peak moves from $\ell=4$--$8$ to $\ell=8$--$16$ as $r_{\rm rms}$ grows from $11$ to $32$.

\paragraph*{Sweeping.}
The calibration field keeps its eddy centers fixed, so a pair crosses the small eddies instead of riding with
them. In the Castro synthetic model~\cite{Castro2026} each center is carried by the coarser generations, and
running $B(t)$ with and without this advection, on identical realizations, isolates the effect. With
$1.2\times10^4$ pairs and four seeds per arm at $0.9\lesssim\lambda\lesssim2.4$, $B(t)-1$ with fixed centers is
$(1.8\pm0.4,\,3.0\pm0.8,\,4.2\pm2.2,\,4.3\pm2.5)\times10^{-3}$ at $\Ku=0.25,\,0.5,\,1,\,2$, compared with
$1.0\times10^{-3}$ for the same field without intermittency. Advecting the centers changes it by
$(0.2\pm0.4)\times10^{-3}$, so sweeping neither creates the excess nor removes it.

\paragraph*{The $B(t)$ estimator on tracked pairs.}
The denominator of $B(t)$ has to use the same estimator as the numerator, otherwise the finite-$N_f$ concavity
bias of $A=(\epsilon_r/\eps)^{1/3}$ does not cancel. It also has to be fitted rather than interpolated through
a few noisy scale points, whose sampling error the pair bootstrap cannot see. Since
$\eul{e^{\omega_r/3}}=(r/L)^{-\chi(1/3)}$ is a smooth power law, we fit it, pooling $43$ scale points into two
parameters, and propagate the fitted curve through the bootstrap. Over the six separations the placebo
scatters about $1$ with r.m.s.\ $0.0072$, while the mean quoted error is $0.0083$, so our error bars are if
anything conservative. The two largest separations extrapolate the Eulerian reference and carry no weight in
the quoted result.

\paragraph*{Measuring the cascade.}
We compute $\epsilon_r$ as a Monte Carlo ball average over $N_f$ points within $r/2$ of $512$ random centers, at
$150$ log-spaced scales. The exponent $\chi(q)$ is a single-snapshot quantity, from which $\nu$ and $\eps$ cancel. The
average is biased, but the bias is known. With $X=X_{\rm true}(1+\delta)$ and ${\rm Var}\,\delta=\sigma_w^2(r)/N_f$,
\begin{equation}
\ln\eul{X^{q}}=\ln\eul{X_{\rm true}^{q}}+\frac{q(q-1)}{2}\frac{\sigma_w^{2}(r)}{N_f},
\label{eq:bias}
\end{equation}
so the exponent picks up $-\tfrac12q(q-1)N_f^{-1}\dd\sigma_w^2/\dd\ln r$. We measure $\sigma_w^2(r)$ from the
same samples and subtract it. With no free parameter, this collapses $N_f=4,8,16,32$ onto one curve at every
$q$. The correction vanishes identically at $q=1$, so $\chi(1)=0.005\pm0.013$ is a null that the estimator
cannot produce by itself, and we quote it as a validation rather than as evidence about the cascade. Our two
estimators share no systematics. One filters the dissipation through a top-hat ball, and the other uses raw
two-point velocity increments, with no filter, no gradients and no $\nu$. They agree at every order,
$\chi(1/3)=-0.0237\pm0.0045$ against $-0.0256\pm0.0072$ and $\chi(2)=+0.203\pm0.101$ against $+0.180\pm0.070$,
and also agree with the reference exponent fitted independently on the $1024^3$ pairs, at a value of $L/\eta$
lower by a factor $\simeq15$. The local slopes do not plateau anywhere in the accessible range (over a factor
$2.8$ in $r$, $\chi(2)$ wanders from $-0.17$ to $+0.63$). A single exponent is therefore not sharply defined at
general $q$, and we quote the scale-to-scale scatter as the error, about six times the regression error of a
global fit. The data do not constrain the shape parameter, and we use $\beta=2/3$, $C_0=2$ throughout.

\paragraph*{Frozen-field pairs at $32768^3$.}
We evolve pair separations through the frozen snapshot with the midpoint held fixed,
$\dd\bm r/\dd t=\bm u(\bm x_m+\bm r/2)-\bm u(\bm x_m-\bm r/2)$, using second-order Runge--Kutta at
$0.2\tau_\eta$ and sixth-order Lagrange interpolation of the velocity. There is neither renewal nor transit, so
each pair keeps its environment. The estimator of $\epsilon_r$, the placebo and the fitted Eulerian reference
are those of Table~\ref{tab:jhtdb}. The reference, fitted over $21$--$460\eta$, gives
$\chi(1/3)=-0.022\pm0.003$, consistent with the value above.

\paragraph*{Sign convention.}
We define $\chi$ by $\eul{\epsilon_r^q}/\eps^{\,q}=(L/r)^{\chi(q)}$, so that $\tau(q)=-\chi(q)$ if
$\eul{\epsilon_r^q}\sim r^{\tau(q)}$. The sign matters. The opposite convention would give
$\xi_E=\tfrac43+\chi(\tfrac13)=1.3027$ and $t^{2.868}$, a sub-Richardson exponent.

\paragraph*{Why $\gamma$ is insensitive at $p=2$.}
The insensitivity of the variance to intermittency is known. Novikov obtained it~\cite{Novikov1989}, and
Boffetta \emph{et al.} recovered it in the multifractal framework, showing that $3-D(h)\ge1-3h$, with equality
at the exponent that realizes $\zeta_3=1$, forces $\alpha_2=3$~\cite{Boffetta1999}. Our $\chi(1)=0$ is the same
exact-flux normalization written differently. It holds for any cascade construction, with $q=1$ a common fixed
point. A log-normal cascade has $\chi_{\rm LN}(q)=\tfrac\mu2q(q-1)$, and the log-Poisson family
$\chi(q)=C_0(\beta^q-1)+qC_0(1-\beta)$ has $\chi(0)=\chi(1)=0$ for any $C_0,\beta$. The rest of the PDF is not
protected, since $\pair{r^p}\propto\kappa^{3p/2}$ samples the cascade at $q=p/2$ and $\chi(p/2)\neq0$ for every
$p\neq2$.

\paragraph*{Model dependence of the fast limit.}
For a log-normal cascade, matching $\chi_{\rm LN}(\tfrac13)=-\mu/9$ to $\chi(\tfrac13)=-0.030617$ gives
$\mu=0.2756$, within the accepted $\mu\simeq0.25\pm0.05$. Over that range the fast-limit exponent goes from
$3.103$ to $3.158$, which is $\pm0.9\%$ of $\gamma$ but $\pm19\%$ of its excess above $3$. The model dependence is
in the excess rather than in the exponent itself.

\paragraph*{Coherent and quenched limits.}
For a self-similar pair PDF and a state frozen at release, $r^{4/3}\propto(At)^2$, so that
$\pair{r^{4/3}A}\propto\eul{A^3}=1$ while $\pair{r^{4/3}}\propto\eul{A^2}=e^{\lambda_0\chi(2/3)}$, both taken at the
release depth $\lambda_0=\ln(L/r_0)$. Hence $B(t)\simeq e^{-\lambda\chi(1/3)}e^{-\lambda_0\chi(2/3)}$. The first factor
is the coherent limit of Fig.~\ref{fig:jhtdb}, in which every pair carries the flux-weighted intensity. The
second, never below one, comes from the spread of intensities at release, which broadens the separation PDF.
For $r_0=10^{-5}L$ it is $1.40$, and at $\lambda=2.63$ the product is $1.52$, close to the $1.494$ of the quenched
closure.

\paragraph*{Moment hierarchy and the exact finite-$r_0$ reference.}
For $K(r)=\kappa r^{\xi}$ in $\partial_tP=r^{1-d}\partial_r[r^{d-1}K\partial_rP]$, the Lamperti substitution
$y=r^{s/2}/[(s/2)\sqrt{2\kappa}]$, with $s=2-\xi$, gives unit diffusion coefficient for every $(d,\xi,\kappa)$,
and a radial drift $c_\ast\kappa r^{\xi-1}$ becomes $(\delta-1)/2y$ with $\delta=(c_\ast+s-1)/(s/2)$. This is a
Bessel process of dimension $\delta$~\cite{RevuzYor1999}, as in Gaw\c{e}dzki--Horvai and
Bernard--Gaw\c{e}dzki--Kupiainen~\cite{GawedzkiHorvai2004}. The point-source solution is $P\propto t^{-d/s}\exp[-r^s/s^2\kappa t]$, with
$\dd\pair{r^p}/\dd t=\kappa p(p{+}d{-}2{+}\xi)\pair{r^{p+\xi-2}}$. At $p=2$ the prefactor is $2(d+\xi)$, as in
Eq.~\eqref{eq:identity}. The amplitudes $(1144/81)C_K^3$ ($d=3$) and $(1280/243)C_K^3$ ($d=2$) are
known~\cite{BoffettaSokolov2002}, and we quote them only as a baseline. With $X=y^2$ obeying BESQ$(\delta)$,
$X_t=tZ$ with $Z\sim\chi'^2(\delta,y_0^2/t)$ and
\begin{equation}
\pair{r^2}(t)=\Big[\tfrac{s}{2}\sqrt{2\kappa}\Big]^{4/s}t^{2/s}\,\mathbb E\big[Z^{2/s}\big],
\label{eq:exact}
\end{equation}
where the outer exponent is $4/s$ and not $2/s$. Fitting over the last factor $3.3$ in time gives
$2.9335,\,2.9853,\,2.9968,\,2.9999$ on the Richardson arm (asymptote $3$) at
$r_0/L=10^{-4},10^{-5},10^{-6},10^{-8}$, and $3.0587,\,3.1240,\,3.1396,\,3.1442$ on the Eulerian arm (asymptote
$3.1444$). At $r_0=10^{-5}L$ the transient is therefore $-0.015$ and $-0.020$, of the same order as the effect
the exponent has to resolve. It is a Batchelor-type transient~\cite{Batchelor1952,Bitane2012}, not a numerical
artifact, and integrating longer at fixed $r_0$ does not remove it. Against these exact references, instead of
the asymptotes, the closure agrees: $2.9840\pm0.0051$ against $2.9897$ (quenched, Table~\ref{tab:scan},
$1.1\sigma$) and $3.12234\pm0.00283$ against $3.12307$ (fast, $0.26\sigma$). Compared with the asymptotes it would
seem to fail at $\sim8\sigma$. The quenched reference is Eq.~\eqref{eq:exact} averaged over the law of $A$ at
$r_0$.

\paragraph*{The two Bessel indices.}
In the homogenized fast limit $c_\ast$ is not $d-1+\xi_E$. Averaging the radial drift at fixed $\omega$ gives
$c_\ast=d-1+\xi=10/3$, while the divergence form built from $K_E$ gives $c_\ast=d-1+\xi_E=3.36395$; the
difference comes from the scale dependence of $\eul{A}$. Hence $\delta_{\rm fast}=9.33695$, against
$2d/(2-\xi_E)=9.43322$. Both drifts scale as $r^{\xi_E-1}$, so the exponent is the same, but the amplitudes
differ by $2.7\%$. At $t=T$ the white arm gives $\pair{r^2}=6.88287\times10^{-3}$, against $6.89991\times10^{-3}$
for $\delta_{\rm fast}$ ($0.25\%$) and $7.08688\times10^{-3}$ for the divergence-form index ($2.9\%$). We use
$\delta_{\rm fast}$.

\paragraph*{Numerical methods and the renewal family.}
We integrate the closure in the Lamperti variable, where the radial step with the cascade state held fixed is
exact. With $\dd\theta=A\,\dd t$, $y_{t+\dd t}=[\dd\theta\,\chi'^2(\delta,y_t^2/\dd\theta)]^{1/2}$. The radial
dynamics therefore has no discretization error, and the only step dependence is in how often the cascade is
refreshed; the fast-limit exponent is stable to $0.001$ between $750$ and $6000$ steps. Runs use $d=3$,
$\xi=4/3$, $\kappa=C_K=1$, $L=1$, $r_0=10^{-5}$, $1.2\times10^5$ pairs and four seeds. The $\tau_\omega$ scan uses
$6\times10^4$ pairs and ten seeds per renewal period (thirty in the two limits). Exponents are fitted over
$0.3T<t\le T$, with $\pair{r^2}(T)=10^{-2}L^2$. In the renewal family each pair redraws $\omega$ from the Eulerian
law at its current $r$, on its own Poisson clock with mean period $\tau_\omega=x\,\tau_r(r_{\rm rms})$, so that
$\tau_\omega/\tau_r=x$ as the pairs separate. The renewal times do not depend on the pairs' states, so
$\eul{e^{\omega_r}}=1$ is preserved exactly (a redraw at any $r'$ returns $e^{\lambda'\chi(1)}=1$), and we
measure $0.998$--$1.007$ across the scan. We chose this family because it preserves the marginal by
construction and keeps $\tau_\omega/\tau_r$ independent of scale, as the scaling argument requires. We do not
claim that it is the physical cascade dynamics. Table~\ref{tab:scan} gives the calibration behind
Fig.~\ref{fig:probe}.

\begin{table}[h]
\caption{The renewal family: fitted growth exponent $\gamma$, exponent $\gamma_B=2(1+\dd\ln B/\dd\ln t)/(2-\xi_E)$
read off $B(t)$ over the same window, $B(t)$, and the cascade normalization. Standard errors over ten seeds
(thirty in the two limits).}
\label{tab:scan}
\begin{ruledtabular}
\begin{tabular}{ccccc}
$\tau_\omega/\tau_r$ & $\gamma$ & $\gamma_B$ & $B(t)$ & $\eul{e^{\omega_r}}$\\
\hline
$0.0002$ & $3.1230\pm0.0016$ & $3.1433\pm0.0004$ & $1.0002$ & $1.0001$\\
$0.01$ & $3.1155\pm0.0022$ & $3.1399\pm0.0015$ & $1.0036$ & $1.0003$\\
$0.02$ & $3.1185\pm0.0041$ & $3.1293\pm0.0008$ & $1.0071$ & $1.0003$\\
$0.04$ & $3.1101\pm0.0024$ & $3.1167\pm0.0022$ & $1.0143$ & $1.0006$\\
$0.07$ & $3.1003\pm0.0029$ & $3.0982\pm0.0022$ & $1.0246$ & $0.9991$\\
$0.1$ & $3.0966\pm0.0031$ & $3.0890\pm0.0021$ & $1.0358$ & $1.0003$\\
$0.16$ & $3.0791\pm0.0033$ & $3.0615\pm0.0028$ & $1.0562$ & $0.9998$\\
$0.25$ & $3.0665\pm0.0041$ & $3.0201\pm0.0036$ & $1.0858$ & $0.9996$\\
$0.5$ & $3.0384\pm0.0053$ & $2.9723\pm0.0066$ & $1.1558$ & $1.0008$\\
$1$ & $3.0039\pm0.0070$ & $2.9445\pm0.0053$ & $1.2492$ & $0.9977$\\
$3$ & $3.0039\pm0.0092$ & $2.9648\pm0.0079$ & $1.3915$ & $1.0001$\\
$10$ & $2.9897\pm0.0074$ & $2.9939\pm0.0087$ & $1.4729$ & $1.0067$\\
$\infty$ & $2.9840\pm0.0051$ & $2.9990\pm0.0051$ & $1.5151$ & $1.0008$\\
\end{tabular}
\end{ruledtabular}
\end{table}

\end{document}